\documentclass[twocolumn]{aastex702}
\usepackage{amsmath}

\shorttitle{$H_0$ from Sirens, Supernovae, and Lenses}
\shortauthors{Qi \& Zhang}

\begin{document}

\title{Cosmological-Model-Independent $H_0$ from GWTC-6.0 Standard Sirens, Unanchored Type Ia Supernovae, and TDCOSMO Time-Delay Lenses}

\author[orcid=0000-0001-7492-874X,gname=Jing-Zhao,sname=Qi]{Jing-Zhao Qi}
\affiliation{Department of Physics \& Liaoning Key Laboratory of Cosmology and Astrophysics, College of Sciences, Northeastern University, Shenyang 110819, China}
\email[show]{qijingzhao@mail.neu.edu.cn}

\author[orcid=0000-0002-6029-1933,gname=Xin,sname=Zhang]{Xin Zhang}
\affiliation{Department of Physics \& Liaoning Key Laboratory of Cosmology and Astrophysics, College of Sciences, Northeastern University, Shenyang 110819, China}
\affiliation{MOE Key Laboratory of Data Analytics and Optimization for Smart Industry, Northeastern University, Shenyang 110819, China}
\affiliation{National Frontiers Science Center for Industrial Intelligence and Systems Optimization, Northeastern University, Shenyang 110819, China}
\email[show]{zhangxin@mail.neu.edu.cn}
\correspondingauthor{Xin Zhang}

\begin{abstract}
Time-delay strong lenses, gravitational-wave (GW) standard sirens, and Type Ia supernovae can be combined through the distance sum rule of the Friedmann--Lema\^itre--Robertson--Walker metric to measure the Hubble constant without assuming an expansion history. The same combination tests the mass-sheet transformation of the lenses, the leading systematic uncertainty of time-delay cosmography, because sirens provide an absolute distance scale that does not involve stellar dynamics. Here unanchored Pantheon+ supernovae determine the shape of the distance--redshift relation over the full redshift range of the lenses, while 297 binary black hole spectral sirens from GWTC-6.0 and the bright siren GW170817 fix its absolute scale. This allows us to use the TDCOSMO 2025 hierarchical likelihood for seven time-delay lenses, whereas analyses calibrated by sirens alone were limited to two. We find $H_0=73.6^{+4.0}_{-3.6}\,{\rm km\,s^{-1}\,Mpc^{-1}}$, nearly twice as precise as the previous siren-calibrated measurement, consistent with the distance ladder, and $1.7\sigma$ above the Planck value. Without stellar kinematics, the sirens alone calibrate the internal mass-sheet parameter of the lenses, $\lambda_{\rm int,0}=1.01^{+0.15}_{-0.11}$, in agreement with the kinematic value. Its uncertainty is about one sixth smaller than with the sirens of GWTC-5.0, whereas $H_0$, whose precision is set by the lenses, changes little. The sirens and the lenses give consistent absolute distance scales, and the result is stable against the distance parameterization and the choice of supernova and lens samples.
\end{abstract}


\section{Introduction} \label{sec:intro}

The value of the Hubble constant inferred from the cosmic microwave background within the flat $\Lambda$CDM model \citep{Planck:2018vyg} differs by about $5\sigma$ from the value measured with the Cepheid--supernova distance ladder \citep{Riess:2021jrx}. Late-universe measurements that depend neither on a cosmological model nor on the local distance ladder are therefore valuable for deciding whether the discrepancy points to new physics or to unrecognized systematics.

Strong gravitational lensing time delays measure the time-delay distance, a combination of three angular diameter distances that has been widely used to constrain cosmological parameters \citep{Wang:2021kxc}. In a Friedmann--Lema\^itre--Robertson--Walker (FLRW) universe these distances are tied together by the distance sum rule \citep{Rasanen:2014mca}, so a lens system can be combined with any independent determination of the distance--redshift relation to constrain $H_0$, the spatial curvature $\Omega_K$, and gravity on galactic scales without assuming a cosmological model \citep{Collett:2019hrr,Liao:2019qoc,Liao:2020zko,Taubenberger:2019qna,Arendse:2019hev,Qi:2022sxm,Wang:2022rvf,Liu:2021xvc}. Unanchored Type Ia supernovae (SNe Ia) provide the shape of the relation with sub-percent precision but no absolute scale, so that in such analyses $H_0$ is fixed entirely by the lenses. Gravitational-wave (GW) standard sirens instead measure absolute luminosity distances \citep{LIGOScientific:2017adf,Jin:2025dvf,Song:2022siz,Jin:2022qnj}. \citet{Cao:2021zpf} proposed to calibrate lens distances with GW sirens, and \citet{Song:2025ddm} applied the idea to real data, combining 47 GWTC-3 sirens with RXJ1131$-$1231 to obtain $H_0=73.22^{+5.95}_{-5.43}\,{\rm km\,s^{-1}\,Mpc^{-1}}$ (lens mass model) and $70.40^{+8.03}_{-5.60}\,{\rm km\,s^{-1}\,Mpc^{-1}}$ (stellar kinematics). \citet{Xiong:2026piv} repeated this analysis with GWTC-4 and two TDCOSMO lenses and found $H_0=83.8^{+12.5}_{-10.2}\,{\rm km\,s^{-1}\,Mpc^{-1}}$ when the mass-sheet transformation (MST) is constrained by kinematics.

These siren-calibrated analyses are restricted by the redshift reach of the GW catalogs. Even at the end of the fourth observing run (O4), the median redshifts of the confident binary black hole (BBH) detections do not exceed $z\approx1.1$ \citep{LVK:GWTC6cat}, whereas six of the eight TDCOSMO 2025 lenses have source redshifts between 1.39 and 2.38 \citep{TDCOSMO:2025dmr}. A low-order polynomial in $z$ fitted to the sirens must then be extrapolated, or the sample must be cut to the two lenses with $z_s<1$.

In this Letter we remove this restriction by letting each probe constrain the quantity it measures best. Unanchored SNe Ia from Pantheon+ \citep{Scolnic:2021amr,Brout:2022vxf} determine the dimensionless distance--redshift relation up to $z\simeq2.3$, 297 BBH spectral sirens from GWTC-6.0 \citep{LVK:GWTC6cat,LIGOScientific:2026pwh} and the bright siren GW170817 fix its absolute scale, and the TDCOSMO 2025 hierarchical likelihood provides the lensing information for all seven time-delay lenses whose source redshifts lie within the supernova coverage. The analysis assumes only the FLRW metric, the distance duality relation \citep{Qi:2024acx}, and general relativity for GW propagation. Because the sirens and the lenses are two independent absolute distance scales, the same framework allows us, after removing the stellar kinematics, to measure the internal mass-sheet parameter of the lenses with a distance scale taken from GW and supernova data alone. This is a test of the leading systematic uncertainty of time-delay cosmography that does not rely on stellar dynamics, and it reaches a precision of 13\% with GWTC-6.0. With the supernova distance shape and seven instead of two usable lenses, the uncertainty of the siren-calibrated $H_0$ decreases from 9.7\% \citep{Song:2025ddm} to 5.2\%. We also repeat the analysis with the sirens of GWTC-5.0 to show what the new catalog adds (Section~\ref{sec:gwtc5}).

\section{Method} \label{sec:method}

\subsection{Distance--redshift relation in FLRW}

We parameterize the dimensionless transverse comoving distance $d(z)\equiv H_0D_M(z)/c$ as
\begin{equation}
d(z) = x + \sum_{n=2}^{5} c_n x^n, \qquad x=\ln(1+z), \label{eq:dz}
\end{equation}
which satisfies $d(0)=0$ and $d'(0)=1$. Above $z=2.3$, where no distance data exist, $d$ is continued linearly in $x$ with continuous value and first derivative. With $D_L=(c/H_0)(1+z)d$ and $D_A=(c/H_0)d/(1+z)$, the FLRW geometry gives, for any curvature $\Omega_K$,
\begin{equation}
\frac{H_0}{H(z)}=\frac{d'(z)}{\sqrt{1+\Omega_Kd^2}},\quad
\frac{dV_c}{dz\,d\Omega}=\left(\frac{c}{H_0}\right)^3\frac{d^2d'}{\sqrt{1+\Omega_Kd^2}}, \label{eq:dvc}
\end{equation}
and the distance sum rule \citep{Rasanen:2014mca} for a lens at $z_l$ and a source at $z_s$,
\begin{equation}
d_{ls}=d_s\sqrt{1+\Omega_Kd_l^2}-d_l\sqrt{1+\Omega_Kd_s^2}, \label{eq:dsr}
\end{equation}
with $d_l=d(z_l)$, $d_s=d(z_s)$, and $d_{ls}=(1+z_s)H_0D_A(z_l,z_s)/c$. The time-delay distance is $D_{\Delta t}=(1+z_l)D_lD_s/D_{ls}=(c/H_0)\,d_ld_s/d_{ls}$. We require $d'>0$ and $1+\Omega_Kd^2>0$ up to $z=3$. Our baseline assumes spatial flatness, $\Omega_K=0$.

The order of equation~(\ref{eq:dz}) was chosen with noise-free mock catalogs that share the redshifts and covariance of Pantheon+ and follow five expansion histories (flat $\Lambda$CDM, $\Lambda$CDM with $\Omega_K=\pm0.2$, and two $w_0w_a$CDM models). For the lens distance combinations $d_ld_s/d_{ls}$ and $d_s/d_{ls}$ of all lens systems used here, the truncation bias of equation~(\ref{eq:dz}) never exceeds $0.04$ times the statistical uncertainty from the real supernova data. A third-order polynomial in $z$, as used by \citet{Song:2025ddm} and \citet{Xiong:2026piv}, gives biases up to $16\sigma$, and even a fourth-order one up to $2.4\sigma$, when it is required to describe the relation out to $z\approx1.8$.

\subsection{Likelihoods}

\textit{Supernovae.} We use the 1590 Pantheon+ light curves of 1473 SNe Ia with $z>0.01$, the sample of the Pantheon+ cosmology analysis without the SH0ES calibration \citep{Brout:2022vxf}, with the full statistical and systematic covariance. The absolute magnitude is marginalized analytically with a flat prior, so the supernovae constrain only $c_n$ and are insensitive to $H_0$ and $\Omega_K$.

\textit{Time-delay lenses.} We use the public TDCOSMO 2025 hierarchical likelihood \citep{TDCOSMO:2025dmr} with all of its data products and model choices. These comprise power-law lens models with an internal MST $\lambda_{\rm int}$ drawn from a Gaussian population with mean $\lambda_{\rm int,0}+\alpha_\lambda(r_{\rm eff}/\theta_{\rm E}-1)$ and scatter $\sigma_\lambda$, a constant velocity anisotropy drawn from a Gaussian population, individual external-convergence distributions, and the axisymmetric Jeans-modeling correction. The only change concerns the cosmology. The angular diameter distances computed from equation~(\ref{eq:dz}), together with $\Omega_K$, are passed to the interpolation interface of hierArc \citep{Birrer:2020tax}, which reproduces the native calculation to $|\Delta\ln\mathcal{L}|<1.1\times10^{-3}$. The hierArc code marginalizes the population distributions by Monte Carlo sampling. We reset the random seed before every evaluation (common random numbers), so that the likelihood is a deterministic and smooth function of the parameters, and changing the seed shifts $H_0$ by only $0.2\sigma$ (Section~\ref{sec:robust}). We keep only lenses whose source redshift is covered by the supernovae ($z_s\le2.26$), which excludes DES~J0408$-$5354 ($z_s=2.375$) and leaves seven time-delay lenses with $0.654\le z_s\le1.789$.

\textit{GW spectral sirens.} We use 297 BBH events with a false-alarm rate below $0.25\,{\rm yr}^{-1}$, from the first observing run (O1) to the end of O4. They are the 302 dark sirens of the GWTC-6.0 cosmology analysis \citep{LIGOScientific:2026pwh,LVK:GWTC6Cosmo} without the five events that contain a confirmed or possible neutron star, with the posterior samples of the same waveform analyses \citep{LVK:GWTC21PE,LVK:GWTC3PE,LVK:GWTC4PE,LVK:GWTC5PE1,LVK:GWTC5PE2,LVK:GWTC6PE}. Compared with the 231 BBHs of the GWTC-5.0 cosmology analysis \citep{LIGOScientific:2026uyd,LVK:GWTC5Cosmo}, the sample adds 61 events from the last part of O4 (O4c), four O4a events that pass the threshold after their false-alarm rates were reevaluated, and the massive binary GW231123, which that analysis had excluded. The GWTC-6.0 cosmology analysis describes neutron stars and black holes with a single mass spectrum. We keep the BBH population model of the GWTC-5.0 analysis, so that differences between the two catalogs reflect the data alone. It has a power law with two Gaussian peaks for the primary mass, a smoothed power law in the secondary mass conditioned on $m_2<m_1$, a common low-mass window function, and a merger rate $\psi(z)=(1+z)^\gamma/[1+((1+z)/(1+z_p))^{\gamma+\kappa}]$ \citep{Madau:2014bja}, implemented as in icarogw \citep{Mastrogiovanni:2023emh}. The hierarchical likelihood \citep{Mandel:2018mve} is
\begin{equation}
\ln\mathcal{L}_{\rm GW}=\sum_{i=1}^{N_{\rm obs}}\ln\left\langle\frac{p_{\rm pop}(m_1^{\rm d},m_2^{\rm d},D_L)}{\pi_{\rm PE}(m_1^{\rm d},m_2^{\rm d},D_L)}\right\rangle_i-N_{\rm obs}\ln\xi, \label{eq:gw}
\end{equation}
where the population density in detector-frame masses and luminosity distance contains the comoving volume of equation~(\ref{eq:dvc}) and the Jacobian $(1+z)^2dD_L/dz$, and $z(D_L)$ is obtained by inverting $D_L=(c/H_0)(1+z)d(z)$. The detectable fraction $\xi$ is estimated with the cumulative O1--O4c sensitivity injections \citep{Essick:2025zed,LVK:GWTC6Sens}, applying the same detection threshold as for the events. We use up to 5000 posterior samples per event, except for the distant event GW250319\_062536, for which we use all 20,000 released samples. With fewer samples its effective sample number falls below the threshold given next when $H_0$ is high, which would truncate the posterior. We require the effective number of injections to exceed $4N_{\rm obs}$ and that of the posterior samples of every event to exceed 20 \citep{Farr:2019rap}. We verified on a grid of $H_0$ that these two conditions reject at most 1\% of the population models drawn from the final chain for $60\le H_0\le110\,{\rm km\,s^{-1}\,Mpc^{-1}}$. The bright siren GW170817 enters through the published $H_0$ posterior \citep{LIGOScientific:2017adf}, as distributed with the GWTC-5.0 cosmology data release \citep{LVK:GWTC5Cosmo}, evaluated at the Hubble-law value $H_0z/[(1+z)d(z)]$ with $z=v_H/c$.

\subsection{Sampling}

The parameters are $H_0$, $c_2,\dots,c_5$, 14 population parameters, the lens hyper-parameters and, in the free-curvature runs, $\Omega_K$. Priors are uniform, with $H_0\in[20,150]\,{\rm km\,s^{-1}\,Mpc^{-1}}$, $c_n\in[-10,10]$, and $\Omega_K\in[-1,1]$. The population and lens priors are those of the GWTC-5.0 and TDCOSMO 2025 analyses. We sample the posterior with emcee \citep{Foreman-Mackey:2012any} using differential-evolution moves. Chains without sirens, and the SN + GW chain defined below, are run until they are longer than 100 integrated autocorrelation times $\tau$ and the estimate of $\tau$ has changed by less than 1\%. The only exception, the run with SLACS lenses, was stopped at $N/\tau=51$. The GWTC-6.0 siren likelihood is evaluated on a GPU, with an implementation that agrees with the CPU version to $|\Delta\ln\mathcal{L}|<10^{-4}$. The joint chains with GWTC-5.0 sirens, which we use for comparison and validation, were stopped at 60,000 steps, corresponding to $N/\tau=40$--61. We tested their stationarity by splitting the last 70\% of each chain into three equal segments, across which the medians of $H_0$, $\lambda_{\rm int,0}$, its scatter, $\alpha_\lambda$, the anisotropy parameter, and, where free, $\Omega_K$ change by at most $0.09$ times their posterior standard deviation. The chains used only for the two siren-related tests of Section~\ref{sec:robust}, the removal of GW231123 and the two-lens fit without supernovae, also have 60,000 steps. In the siren-only and SN + GW chains of these tests, $H_0$ is sampled for at least $99\,\tau$ and its median drifts by at most $0.05$ standard deviations, while the slowest mass-spectrum parameters reach only $N/\tau=25$--73. The two-lens joint chain has $N/\tau=25$. We discard the first $\max(2\tau,0.2N)$ steps and thin by $\tau/2$.

We denote the Pantheon+ supernovae by SN, the seven lenses by TD7, and the 297 BBH sirens together with GW170817 by GW. Our baseline analysis combines SN, TD7 with stellar kinematics, and GW, describes $d(z)$ by equation~(\ref{eq:dz}) with $\Omega_K=0$, and keeps the model choices of TDCOSMO 2025 and the BBH population model described above. Every other run in Table~\ref{tab:results} and Figure~\ref{fig:forest} changes one of these ingredients.

The sirens and the lenses share only $H_0$ and $c_n$, and the supernovae determine $c_n$ far more precisely than the sirens do. The $H_0$ posterior of the SN + GW chain, whose prior is flat, therefore acts as the siren likelihood of $H_0$. We obtain the GWTC-6.0 results that include lenses by weighting the SN + TD7 chains with this likelihood. For the run without kinematics we weight the GWTC-5.0 chain by the ratio of the GWTC-6.0 and GWTC-5.0 siren likelihoods. Applied to GWTC-5.0, the weighting reproduces the medians and 68\% bounds of $H_0$ and $\lambda_{\rm int,0}$ in three directly sampled joint chains to within $0.1\sigma$. The two-lens fit without supernovae in Section~\ref{sec:robust} needs a different weight, because $c_2$ and $c_3$ are then free. We weight its GWTC-5.0 chain by the ratio of the joint densities of $(H_0,c_2,c_3)$ in the siren-only chains of the two catalogs, which we estimate by logistic regression. Applied to the GWTC-5.0 siren-only chain, this weight reproduces the medians and 68\% bounds of the GWTC-6.0 chain to within $0.1\sigma$.

\section{Results} \label{sec:results}

\begin{figure*}
\centering
\includegraphics{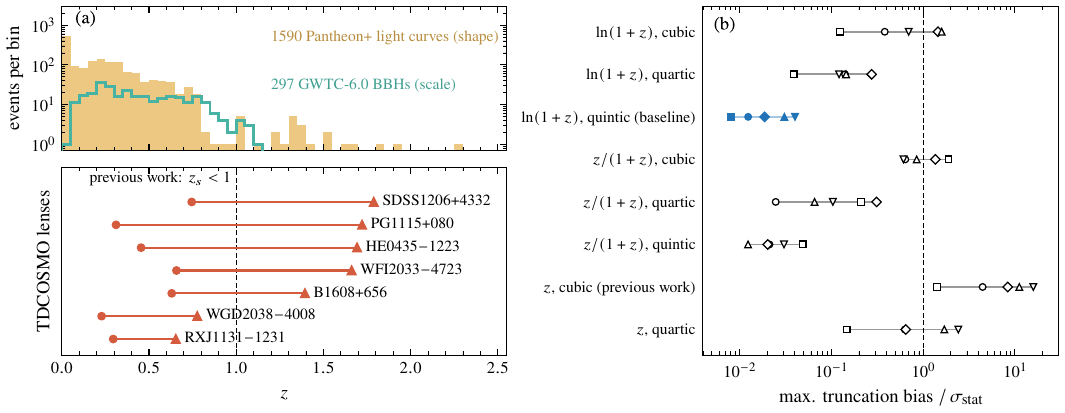}
\caption{Supernovae carry the absolute scale of the sirens to the source redshifts of all seven lenses, and the $\ln(1+z)$ expansion does so without truncation bias. (a) Top: redshifts of the 1590 Pantheon+ light curves (1473 SNe Ia, filled) and median redshifts of the 297 GWTC-6.0 BBH events under the baseline reconstruction (step line). GW170817 ($z=0.01$) is not shown. Bottom: lens (circle) and source (triangle) redshifts of the seven TDCOSMO lenses. Analyses that calibrate the lenses with sirens alone are restricted to the two systems with $z_s<1$ (dashed line). (b) Largest bias of the lens distance combinations $d_ld_s/d_{ls}$ and $d_s/d_{ls}$, over the TDCOSMO and SLACS lens redshifts, in units of their statistical uncertainty from Pantheon+, when noise-free mock supernovae from five expansion histories are fitted with polynomials of the indicated variable and degree. Markers denote the mock cosmologies: flat $\Lambda$CDM (circle), $\Omega_K=+0.2$ (square), $\Omega_K=-0.2$ (diamond), $(w_0,w_a)=(-0.7,-1.0)$ (upward triangle), and $(-1.2,+0.8)$ (downward triangle). The baseline, equation~(\ref{eq:dz}), is shown in blue.}
\label{fig:overview}
\end{figure*}

\begin{figure*}
\centering
\includegraphics{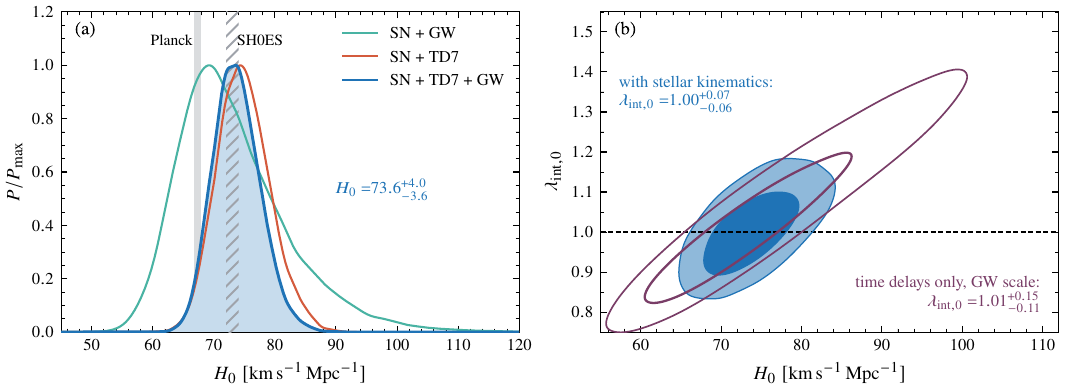}
\caption{The sirens and the lenses give consistent absolute distance scales, and without stellar kinematics the sirens alone fix the internal mass sheet of the lenses. (a) Marginalized posteriors of $H_0$, normalized to their maxima, from supernovae and sirens (SN + GW), supernovae and the seven lenses with stellar kinematics (SN + TD7), and all data (SN + TD7 + GW). Here and in the following figures, GW denotes the 297 BBH spectral sirens together with GW170817. The gray band and the hatched band mark the Planck \citep{Planck:2018vyg} and SH0ES \citep{Riess:2021jrx} values. (b) 68\% and 95\% credible regions of $H_0$ and the mean internal MST parameter $\lambda_{\rm int,0}$ with stellar kinematics (filled) and with the time delays alone (contours). In both cases the supernovae and the sirens are included.}
\label{fig:h0lambda}
\end{figure*}

\begin{figure*}
\centering
\includegraphics{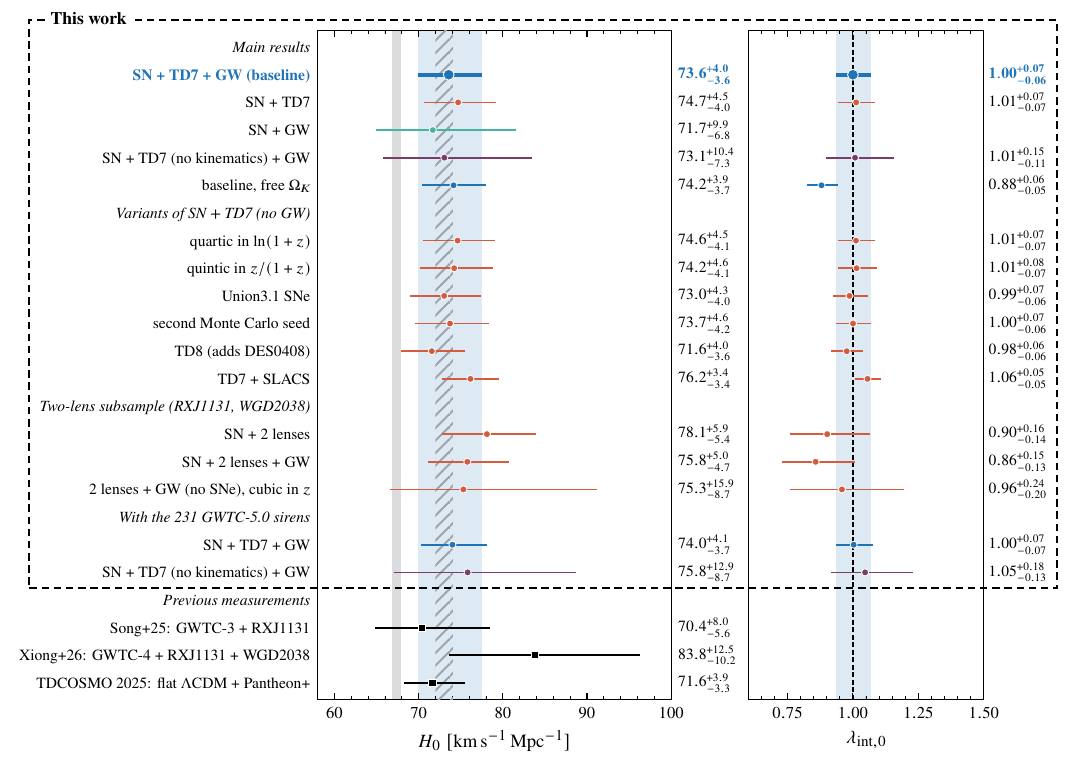}
\caption{The result is stable against the distance parameterization, the supernova sample, the lens sample, and the siren catalog. Medians and 68\% credible intervals of $H_0$ (left) and $\lambda_{\rm int,0}$ (right). The dashed box encloses all results obtained in this work, and the baseline, our main measurement of $H_0$, is highlighted in bold blue. The shaded column marks the 68\% interval of the baseline. The variants (second group) change one ingredient of SN + TD7 at a time, and TD8 adds DES~J0408$-$5354, whose source lies beyond the supernova coverage. The third group uses only RXJ1131$-$1231 and WGD2038$-$4008, the lenses of \citet{Xiong:2026piv}. Its last row drops the supernovae and describes $d(z)$ by a cubic polynomial in $z$, as in that work. The fourth group repeats two analyses with the 231 BBH sirens of GWTC-5.0. Previous measurements (squares) are from \citet{Song:2025ddm} with the kinematic treatment of the MST, \citet{Xiong:2026piv}, and the released flat-$\Lambda$CDM chain of \citet{TDCOSMO:2025dmr} for TDCOSMO and Pantheon+. The gray and hatched bands are as in Figure~\ref{fig:h0lambda}.}
\label{fig:forest}
\end{figure*}

\begin{deluxetable}{lccc}
\tablecaption{Posterior medians and 68\% credible intervals \label{tab:results}}
\tablehead{\colhead{Data} & \colhead{$H_0$} & \colhead{$\lambda_{\rm int,0}$} & \colhead{$N/\tau$} \\ \colhead{} & \colhead{(km s$^{-1}$ Mpc$^{-1}$)} & \colhead{} & \colhead{}}
\startdata
SN + TD7 + GW (baseline)\tablenotemark{a} & $73.57^{+3.98}_{-3.60}$ & $1.00^{+0.07}_{-0.06}$ & \nodata \\
SN + TD7 & $74.69^{+4.48}_{-4.02}$ & $1.01^{+0.07}_{-0.07}$ & 103 \\
SN + GW & $71.68^{+9.90}_{-6.75}$ & \nodata & 107 \\
SN + TD7 (no kin.) + GW\tablenotemark{a} & $73.05^{+10.39}_{-7.34}$ & $1.01^{+0.15}_{-0.11}$ & \nodata \\
Baseline, free $\Omega_K$\tablenotemark{a,b} & $74.15^{+3.90}_{-3.72}$ & $0.88^{+0.06}_{-0.05}$ & \nodata \\
SN + TD7, free $\Omega_K$\tablenotemark{b} & $75.32^{+4.25}_{-4.15}$ & $0.89^{+0.06}_{-0.06}$ & 101 \\
BBH only, flat $\Lambda$CDM\tablenotemark{c} & $69.09^{+15.89}_{-13.36}$ & \nodata & 108 \\
\enddata
\tablenotetext{a}{Obtained by weighting an existing chain with the siren likelihood of $H_0$ (Section~\ref{sec:method}).}
\tablenotetext{b}{$\Omega_K=0.80^{+0.14}_{-0.27}$ in both runs, limited by the prior upper bound $\Omega_K\le1$ (Section~\ref{sec:robust}).}
\tablenotetext{c}{$\Omega_{\rm m}=0.3065$ (Section~\ref{sec:validation}).}
\tablecomments{SN denotes the Pantheon+ supernovae, TD7 the seven TDCOSMO 2025 time-delay lenses, and GW the 297 GWTC-6.0 BBH spectral sirens together with GW170817. In the row marked ``no kin.'' the stellar velocity dispersions are removed. The quantity $N/\tau$ is the chain length in units of the largest integrated autocorrelation time.}
\end{deluxetable}

\begin{deluxetable*}{llccc}
\tablecaption{Results with the sirens of GWTC-5.0 and GWTC-6.0 \label{tab:gwtc5}}
\tablehead{\colhead{Data} & \colhead{Parameter} & \colhead{GWTC-5.0} & \colhead{GWTC-6.0} & \colhead{Change of the 68\% width} \\ \colhead{} & \colhead{} & \colhead{(231 BBHs)} & \colhead{(297 BBHs)} & \colhead{}}
\startdata
SN + GW & $H_0$ & $74.12^{+12.85}_{-8.00}$ & $71.68^{+9.90}_{-6.75}$ & $-20\%$ \\
SN + TD7 + GW (baseline) & $H_0$ & $74.01^{+4.14}_{-3.70}$ & $73.57^{+3.98}_{-3.60}$ & $-3\%$ \\
 & $\lambda_{\rm int,0}$ & $1.00^{+0.07}_{-0.07}$ & $1.00^{+0.07}_{-0.06}$ & $-4\%$ \\
SN + TD7 (no kin.) + GW & $H_0$ & $75.82^{+12.86}_{-8.74}$ & $73.05^{+10.39}_{-7.34}$ & $-18\%$ \\
 & $\lambda_{\rm int,0}$ & $1.05^{+0.18}_{-0.13}$ & $1.01^{+0.15}_{-0.11}$ & $-17\%$ \\
BBH only, flat $\Lambda$CDM & $H_0$ & $75.00^{+20.25}_{-18.21}$ & $69.09^{+15.89}_{-13.36}$ & $-24\%$ \\
\enddata
\tablecomments{$H_0$ in km s$^{-1}$ Mpc$^{-1}$. Supernovae, lenses, and all model choices are the same in both columns. GW includes GW170817. The two samples share 231 events, so the shifts between the columns are not differences between independent measurements.}
\end{deluxetable*}

\subsection{Validation} \label{sec:validation}

Two checks connect our pipeline with published analyses. With the 231 GWTC-5.0 sirens alone, flat $\Lambda$CDM and $\Omega_{\rm m}=0.3065$, we obtain $H_0=75.0^{+20.2}_{-18.2}\,{\rm km\,s^{-1}\,Mpc^{-1}}$, in agreement with the result of the GWTC-5.0 cosmology analysis for the same events and population model, $73.9^{+20.5}_{-16.8}\,{\rm km\,s^{-1}\,Mpc^{-1}}$ \citep{LIGOScientific:2026uyd}. No such result was published for GWTC-6.0, whose cosmology analysis uses all 302 dark sirens and a mass spectrum that includes neutron stars. It finds $68.7^{+12.2}_{-12.1}\,{\rm km\,s^{-1}\,Mpc^{-1}}$ from spectral sirens and $71.0^{+9.3}_{-6.4}\,{\rm km\,s^{-1}\,Mpc^{-1}}$ after adding GW170817 \citep{LIGOScientific:2026pwh}. Our corresponding values are $69.1^{+15.9}_{-13.4}\,{\rm km\,s^{-1}\,Mpc^{-1}}$ for the 297 BBHs in flat $\Lambda$CDM and $71.7^{+9.9}_{-6.8}\,{\rm km\,s^{-1}\,Mpc^{-1}}$ for SN + GW, consistent with these although the samples and mass models differ. With supernovae and all eight TDCOSMO lenses, our cosmology-independent reconstruction gives $71.6^{+4.0}_{-3.6}\,{\rm km\,s^{-1}\,Mpc^{-1}}$, the value found by TDCOSMO 2025 for the same data in flat $\Lambda$CDM, $71.6^{+3.9}_{-3.3}\,{\rm km\,s^{-1}\,Mpc^{-1}}$ \citep{TDCOSMO:2025dmr}. The check with the lenses shows that, once the supernovae fix the shape of $d(z)$, dropping the cosmological model costs almost no precision.

\subsection{The Hubble constant} \label{sec:h0}

Figure~\ref{fig:h0lambda}(a) and Table~\ref{tab:results} summarize the measurements of $H_0$. The sirens and the lenses each provide an absolute distance scale. With SN + GW, the supernovae fix the shape of $d(z)$, so that $H_0$ alone converts each measured $D_L$ into a redshift and a source-frame mass. The sirens constrain $H_0$ because only the correct value places the features of the source-frame mass spectrum at the same masses for near and distant events. Supernovae and sirens give $H_0=71.7^{+9.9}_{-6.8}\,{\rm km\,s^{-1}\,Mpc^{-1}}$ (12\%), supernovae and the seven lenses give $74.7^{+4.5}_{-4.0}\,{\rm km\,s^{-1}\,Mpc^{-1}}$ (5.7\%), and the two scales agree within $0.3\sigma$. Combining all data, we obtain
\begin{equation}
H_0=73.6^{+4.0}_{-3.6}\,{\rm km\,s^{-1}\,Mpc^{-1}} \quad (5.2\%),
\end{equation}
with $\lambda_{\rm int,0}=1.00^{+0.07}_{-0.06}$. The result depends neither on a model of the expansion history nor on the local distance ladder. It agrees with SH0ES ($0.1\sigma$) and lies $1.7\sigma$ above the Planck value. With stellar kinematics included, the precision is set mainly by the lenses, and the sirens reduce the uncertainty of $H_0$ by 11\%. Compared with the kinematic analysis of \citet{Song:2025ddm}, $70.4^{+8.0}_{-5.6}\,{\rm km\,s^{-1}\,Mpc^{-1}}$ (9.7\%), the precision improves by a factor of 1.9. Within our analysis, the supernovae improve the precision in two ways (Section~\ref{sec:robust}). For the two lenses with $z_s<1$, replacing the siren-only cubic distance shape by the supernova shape reduces the uncertainty of $H_0$ from 16.3\% to 6.4\%. The five additional lenses that the supernovae make usable (Figure~\ref{fig:overview}) reduce it further to 5.2\%.

\subsection{Mass-sheet transformation calibrated by sirens} \label{sec:mst}

Without stellar kinematics, the time delays constrain only the product $\lambda_{\rm int}D_{\Delta t}\propto\lambda_{\rm int}/H_0$ \citep{Schneider:2013sxa}, so that $H_0$ and $\lambda_{\rm int,0}$ are fully degenerate (Figure~\ref{fig:h0lambda}(b)). In this analysis we keep the time-delay likelihoods of TDCOSMO 2025 and their external convergence, and drop the velocity dispersions together with the anisotropy parameters. The dependence of $\lambda_{\rm int}$ on $r_{\rm eff}/\theta_{\rm E}$, which only the kinematics constrain, is fixed to $\alpha_\lambda=0$, consistent with the kinematic result $\alpha_\lambda=-0.02^{+0.07}_{-0.08}$. The chain was sampled with the binned time-delay likelihood of hierArc. Importance reweighting to the kernel-density form used by TDCOSMO 2025 and in our other runs has an effective sample size of 99\% and changes no quoted digit. The siren scale breaks this degeneracy and gives
\begin{equation}
\lambda_{\rm int,0}=1.01^{+0.15}_{-0.11} \quad (13\%),
\end{equation}
in agreement with the value obtained with kinematics, $1.00^{+0.07}_{-0.06}$. The kinematic constraint rests on assumptions about the stellar orbits and the mass profile of the deflector, which are the leading systematic uncertainties of time-delay cosmography \citep{TDCOSMO:2025dmr}. The siren constraint is independent of them, of the distance ladder, and of the expansion history. This is the first determination of the internal mass sheet of time-delay lenses from GW data. The agreement means that the mass profiles inferred with the help of stellar dynamics predict the same absolute distances as gravitational waves, at the 13\% level. The precision of the test is set by that of the siren scale. If the uncertainty of the spectral-siren $H_0$ decreases as the inverse square root of the number of events, about three to four times the present sample would bring the uncertainty of $\lambda_{\rm int,0}$ to that of the kinematic constraint, about 7\%. This is a rough estimate that ignores changes in the detector sensitivity and population.

\subsection{Gain from GWTC-5.0 to GWTC-6.0} \label{sec:gwtc5}

Table~\ref{tab:gwtc5} compares the results with the sirens of GWTC-5.0 and GWTC-6.0, with all other data and model choices unchanged. The new catalog acts on the quantities that depend on the siren scale. The 68\% interval of $H_0$ from supernovae and sirens shrinks by 20\%. Part of this follows from the lower median, since the uncertainty of an absolute scale is proportional to its value, and the relative uncertainty decreases from 14.1\% to 11.6\%. An inverse square-root dependence on the number of BBHs alone would give 12.4\%. The spectral-siren analysis of the LVK Collaboration improves by a similar amount, 15\% \citep{LIGOScientific:2026pwh}. The siren calibration of $\lambda_{\rm int,0}$ inherits this gain, and its uncertainty decreases from 15\% to 13\%. The baseline $H_0$ is dominated by the lenses. It gains 3\% in precision and moves by $-0.4\,{\rm km\,s^{-1}\,Mpc^{-1}}$. All central values shift by less than $0.3\sigma$ of the GWTC-5.0 uncertainty, and the conclusions drawn from the two catalogs are the same.

\subsection{Robustness} \label{sec:robust}

Figure~\ref{fig:forest} shows that the result is stable. Replacing equation~(\ref{eq:dz}) by a quartic in $\ln(1+z)$ or a quintic in $z/(1+z)$ changes $H_0$ by at most $0.1\sigma$, and replacing Pantheon+ by Union3.1 \citep{Rubin:2023jdq} by $0.4\sigma$. Repeating the analysis with a different seed for the Monte Carlo marginalization of hierArc shifts $H_0$ by $0.2\sigma$, which we take as the residual numerical uncertainty. Adding DES~J0408$-$5354, whose source at $z_s=2.375$ lies beyond the supernovae and relies on the linear continuation of $d(z)$, lowers $H_0$ by $0.8\sigma$ and reproduces the flat-$\Lambda$CDM value of TDCOSMO 2025 (Section~\ref{sec:validation}). Adding the SLACS lenses with resolved kinematics as external constraints on the MST raises $H_0$ to $76.2^{+3.4}_{-3.4}\,{\rm km\,s^{-1}\,Mpc^{-1}}$ and $\lambda_{\rm int,0}$ to $1.06\pm0.05$, the same shift as in the TDCOSMO 2025 analysis, where SLACS raises the flat-$\Lambda$CDM value from 71.6 to $74.1\,{\rm km\,s^{-1}\,Mpc^{-1}}$. Removing GW231123 from the sirens changes the baseline by less than $0.1\sigma$, to $73.3^{+3.9}_{-3.6}\,{\rm km\,s^{-1}\,Mpc^{-1}}$, and the siren-calibrated mass sheet to $\lambda_{\rm int,0}=0.99^{+0.13}_{-0.10}$. This event pushes the upper cutoff of the BBH mass spectrum toward its prior bound of $200\,M_\odot$, but the cutoff is uncorrelated with $H_0$ (correlation coefficient $-0.08$). Restricting the lenses to RXJ1131$-$1231 and WGD2038$-$4008, the sample of \citet{Xiong:2026piv}, gives $78.1^{+5.9}_{-5.4}\,{\rm km\,s^{-1}\,Mpc^{-1}}$ with $\lambda_{\rm int,0}=0.90^{+0.16}_{-0.14}$, so the two-lens subsample also prefers a higher value, although it remains consistent with the baseline. Adding the sirens to these two lenses gives $75.8^{+5.0}_{-4.7}\,{\rm km\,s^{-1}\,Mpc^{-1}}$ and $\lambda_{\rm int,0}=0.86^{+0.15}_{-0.13}$. In a setting close to that of \citet{Xiong:2026piv}, with no supernovae and $d(z)$ a cubic polynomial in $z$, the GWTC-6.0 sirens and the two lenses give $H_0=75.3^{+15.9}_{-8.7}\,{\rm km\,s^{-1}\,Mpc^{-1}}$ and $\lambda_{\rm int,0}=0.96^{+0.24}_{-0.20}$. Without supernovae the shape of $d(z)$ is fixed by the sirens alone, and the $H_0$ posterior becomes broad and skewed toward high values. The central value of \citet{Xiong:2026piv} lies within the 68\% interval of this posterior. It is therefore within the range expected for two lenses with a siren-only distance shape, and it is not in tension with the baseline.

Freeing the spatial curvature leaves $H_0=74.2^{+3.9}_{-3.7}\,{\rm km\,s^{-1}\,Mpc^{-1}}$ almost unchanged but does not constrain $\Omega_K$. The supernovae measure $d(z)$ directly and are insensitive to $\Omega_K$, which enters only through the lens distance $d_{ls}$ in equation~(\ref{eq:dsr}) and, weakly, through the comoving volume of the sirens in equation~(\ref{eq:dvc}). A larger $\Omega_K$ lowers $d_{ls}/d_s$, and the kinematic data compensate with a smaller $\lambda_{\rm int}$. The posterior of $\Omega_K$ therefore rises monotonically to the prior bound, with $\Omega_K=0.80^{+0.14}_{-0.27}$ both with and without the sirens, while $\lambda_{\rm int,0}$ decreases to $0.88^{+0.06}_{-0.05}$. These values reflect the prior range and are not evidence for an open universe. In analyses within non-flat $\Lambda$CDM, $\Omega_K$ also changes the shape of $d(z)$ and is constrained by the supernovae \citep{TDCOSMO:2025dmr}. With current data the sum-rule approach cannot measure the curvature unless the MST is fixed independently, and we take the flat case as our baseline, consistent with model-independent null tests of spatial flatness \citep{Wu:2022fmr}.

\section{Conclusions} \label{sec:conclusions}

We have measured the Hubble constant from three independent kinds of data, each used for the quantity it measures best. Unanchored Pantheon+ supernovae give the shape of the distance--redshift relation, GWTC-6.0 spectral sirens and GW170817 fix its absolute scale, and the TDCOSMO 2025 hierarchical likelihood provides the time-delay distances. The FLRW distance sum rule connects them without a model of the expansion history. The supernovae extend the siren calibration to source redshifts up to 1.79, so that seven lenses can be used instead of the two in earlier siren-calibrated analyses. The resulting 5.2\% measurement, $H_0=73.6^{+4.0}_{-3.6}\,{\rm km\,s^{-1}\,Mpc^{-1}}$, is 1.9 times more precise than the kinematic result of \citet{Song:2025ddm}. It agrees with SH0ES within $0.1\sigma$, and changing the distance parameterization, the supernova sample, or the lens sample shifts it by less than $1\sigma$.

The sirens provide an absolute distance scale that is independent of the stellar dynamics of the lenses. Without kinematics, they give $\lambda_{\rm int,0}=1.01^{+0.15}_{-0.11}$, in agreement with the kinematic value. Gravitational waves thus test the leading systematic uncertainty of time-delay cosmography at the 13\% level without any assumption about stellar orbits. This is where the new siren catalog matters most. From GWTC-5.0 to GWTC-6.0 the uncertainty of $\lambda_{\rm int,0}$ falls by about one sixth, while the lens-dominated $H_0$ improves by only 3\%. The test will sharpen as the siren catalogs grow. The fifth observing run will add many more BBH events, space-based detectors such as TianQin, Taiji, and their joint network with LISA will extend standard-siren measurements of $H_0$ to higher redshifts \citep{Wang:2019tto,Zhao:2019gyk,Jin:2023sfc}, and the TDCOSMO 2026 sample of 11 lenses \citep{TDCOSMO:2026dxn} can be included once its likelihood is public. With independent constraints on the MST, the same framework will also measure the spatial curvature.

\begin{acknowledgments}
This work was supported by the National Natural Science Foundation of China (Grant Nos. 12675064, 12533001, 12575049, 12473001, 12305068, and 12305069), the National SKA Program of China (Grant Nos. 2022SKA0110200 and 2022SKA0110203), the China Manned Space Program (Grant No. CMS-CSST-2025-A02), and the Programme of Introducing Talents of Discipline to Universities (Grant No. B16009). This research has made use of data or software obtained from the Gravitational Wave Open Science Center (gwosc.org), a service of the LIGO Scientific Collaboration, the Virgo Collaboration, and KAGRA. We thank the TDCOSMO collaboration for the public release of their likelihoods and chains.
\end{acknowledgments}

\begin{contribution}
J.-Z.Q.\ conceived and designed the study, carried out the analysis, and wrote the manuscript. X.Z.\ supervised the project, contributed to the interpretation of the results, and revised the manuscript.
\end{contribution}

\software{emcee \citep{Foreman-Mackey:2012any}, hierArc \citep{Birrer:2020tax}, Astropy \citep{Astropy:2022ucr}, GetDist \citep{Lewis:2019xzd}, NumPy \citep{Harris:2020xlr}, SciPy \citep{Virtanen:2019joe}, Matplotlib \citep{Hunter:2007ouj}}

\section*{AI Use Disclosure}

The authors conceived the study, formulated the physical models and statistical methodology, and directed all stages of the analysis and scientific interpretation. During the preparation of this work, the authors used generative AI tools (Anthropic's Claude Opus 5.5, OpenAI's Codex, and Google's Gemini) under direct supervision strictly as assistive aids for language polishing, routine code implementation, and supplementary consistency checks. All analytical derivations, numerical pipelines, results, figures, and cited references were independently inspected, verified, and finalized by the authors, who take full responsibility for the scientific content and conclusions of this work.

\bibliography{refs}{}
\bibliographystyle{aasjournalv7.1}

\end{document}